\documentclass[english]{article}
\usepackage[latin9]{inputenc}
\usepackage{graphicx}
\usepackage{hyperref}
\usepackage{multirow}
\usepackage[top=2.5cm]{geometry}
\usepackage{authblk}
\usepackage{cite}
\usepackage{comment}
\usepackage[dvipsnames]{xcolor}
\usepackage{amssymb}

\makeatletter

\providecommand{\tabularnewline}{\\}

\makeatother

\usepackage{babel}
\usepackage{amsmath}
\usepackage{slashed}

\title{The Outer Limits of SU(3)}
\author[1]{Katherine Schwind\thanks{schwind.44@osu.edu}}
\author[1]{Linda M. Carpenter\thanks{lmc@physics.osu.edu}}

\affil[1]{\emph{Department of Physics and CCAPP, The Ohio State University,
191 W. Woodruff Avenue, Columbus, OH 43210, U.S.A.}}

\begin{document}

\maketitle

\begin{abstract}
We consider effective operator models of exotic particles with the highest dimensional representations of SU(3) and SU(2) that are phenomenologically accessible through 2-2 and 2-3 hadronic processes   In an attempt to find the most unusual signatures, we  study the operators which lead to the double and triple production of particles in identical SU(3)/SU(2) representation. Particle double production involves two particles   same representation X, rather than in representations X$\overline{X}$.  We consider double production of exotic fermions and bosons. Triple particle production involves  production of three particles in representation X without conjugates, we study triple production of exotic bosons. We write operators for arbitrarily high color/SU(2) charge for exotics that lead to gluon fusion and quark fusion production processes. We catalog the accessible particles by SU(3)xSU(2)xU(1) charge. We also discuss the gauge-spin selection rules based on the symmetries of the operators. 

\end{abstract}

\section{Introduction}
A general strategy to maximize phenomenological coverage of theory space is to consider more general classes of exotic effective operator models through which SM particles may couple to other sectors. Often these exotic sectors lay outside of standard BSM paradigms, for example supersymmetry. One powerful tool in the study of general exotics is effective operator models, where couplings between the Standard Model and the exotic sector are captured by a set of effective interactions suppressed by appropriate powers of an effective cut-off. Through general exotic EFTS, resonant decay signatures can be found, for example \cite{Han:2023djl}\cite{Han:2025wdy}\cite{Han:2010rf}\cite{Blum:2016szr}\cite{Jeltema:2020fmo}. Theories with off-shell exotics correspond to operators in SMEFT, the Standard Model Effective Fields Theory\cite{Grzadkowski:2010es}\cite{Lehman:2014jma}\cite{Murphy:2020rsh}.

In recent work, we have used Light Exotics Effective Field Theory (LEX-EFT) to catalog the phenomenological portals through which particles of exotic charge may interact with the Standard Model (SM)\cite{Carpenter_2023}. Specifically, we have examined the full range of quantum numbers which one can access through single production processes involving one BSM state and two or more SM states\cite{Carpenter:2021rkl}\cite{Carpenter:2024hvp}\cite{Carpenter:2024jje}\cite{Carpenter:2025aaq}\cite{Carpenter:2025cys}. This is part of a growing program to more generally study exotic particles. We have mostly focused on effective operators up to dimension 6. At this relatively low dimension, we have found that the quantum numbers of singly producible exotic states can still be quite unique. Some of the more interesting states that we have found include bi-adjoints of SU(3) and SU(2), SU(3) 15-plets, and states with multiple lepton number. Recently we considered exotic EFT models in the quark gluon and gluon-gluon portals up to dimension 7. There we found it possible to access the single production of particles in high dimensional SU(3) representations such as 35,42, and 64-plets\cite{Schwind:2026isl}. The operators that lead to the single production of exotic particles, also ensure the particle can decay back down to SM particles, through the same effective operator.

In this paper, we shift our focus from these single production processes. Instead, we choose to explore effective operators that allow the production of multiple exotic particles in either double or triple production. In this work we address effective interactions with non-standard color contractions whose operator structure departs from Drell-Yan pair production processes. We focus on operators that allow the multiple production of exotics in the same SM gauge representation. Particle double production allows two particles in the same gauge representation appear in the process, rather than particles in a representation and its conjugate. For exotic scalars $\phi$ this means exotic double production production of $SMSM\rightarrow \phi\phi$ rather than $SMSM\rightarrow \phi\overline{\phi}$. For exotic fermions $\psi$ we study operators that lead to processes $SM SM \rightarrow \overline{\psi^c}\psi $ rather than $SMSM \rightarrow \overline{\psi}\psi $.  We also study exotic triple production of bosons in processes $SM SM\rightarrow XXX$ where we produce 3 particles in the same gauge representation.  In both scenarios, explore the theoretical highest charges of SU(3) and SU(2) that one could access through effective operators. We will see that in the operator analysis find gauge spin selection  operator symmetries that limit the quantum numbers of accessible exotic particles.  

This paper proceeds as follows, in Section 2 we study the double production of exotic bosons and fermions from gluon and quark fusion.  In Section 3 we enumerate the effective operators that generate  triple production of exotic bosons from gluon and quark fusion. Section 4 briefly addresses other types of exotic triple production processes and explore some exotic particle decays. Section 5 concludes.

\subsection*{Note on particle representations}

We briefly discuss our conventions for SM gauge group representations. Objects in various representations of SU(3) are identified by their number of upper and lower fundamental indices.  Particles in various representations may have $n$ upper and $m$ lower fundamental symmetrized indices \cite{Coleman:1965afp}\cite{Coleman:1985rnk}, we can write these explicitly
\begin{equation}
X^{i_1..i_n}_{j_1...j_m} .
\end{equation}
 The dimensionality of of the SU(3) representation is then given by 
 \begin{equation}
 dim(n,m)=\frac{1}{2}(n+1)(m+1)(n+m+2).
 \end{equation}
Throughout this work we will use this notation for exotics.

 The representations of $\mathrm{SU}(2)$ are totally symmetric rank n tensors of dimension 2, thus the dimensionality of the representation is n+1. For example the rank 2 tensor is the 3 dimensional representation of SU(2). This maps to a simple spin algebra, the rank n tensor maps to an object of spin $J$ where the dimensionality of the SU(2) representation is $2J+1$. The SU(2) tensor product rule of objects with spins $J_1$ and $J_2$ is
\begin{align}
J_1 \otimes J_2 = J_1+J_2 \oplus J_1+J_2-1 \oplus \dots \oplus J_1-J_2.
\end{align}

\section{Double Exotic Production}
We start by examining the range of exotic particle representations under $(SU(3),SU(2),U(1))$ that can be accessed through double production of light exotic states through effective operators. We will see that exotic EFT's can access interesting production processes that differ in important physical ways from tree level QCD pair production. In particular here we are interested in processes where we produce to states in the same SM representations $XX$ rather than a particle and its conjugate $x\overline{X}$.   

We will discuss pair production of Light Exotics(LEX states) in various Lorentz, SU(2) and SU(3) representations. In what follows below we  will be searching for various symmetry properties of operators that will lead to selection rules that determine which type of exotics are accessible in various processes. Some of these color spin-selection rules appeared in our work on single production of color charged exotics and involve interplay between Lorentz structure and gauge structure of the operators \cite{Schwind:2026isl}. We will call generic bosonic exotics states $\phi$, and exotic fermionic states $\psi$.  We first consider the exotic bi-linears.

We will first note that the bi-linears $\overline{\psi}\psi$ and $\overline{\phi}\phi$ have no particular symmetry properties on their own as these bi-linears involve two distinct particles.  

However, we can construct other types of particle bi-linears that involve identical particles.  These are $\phi\phi$ for bosons and $\overline{\psi}^C\psi$ for fermions. These bi-linears are involved in what we will call "double production of particles" and operators with these bi-linears will have particular symmetries.

\subsubsection*{Fermionic LEX states}

We will now discuss the symmetry properties of fermion bi-linears starting with $\overline{\psi}^C\psi$.

We now check the properties of the bilinear $\overline{\psi}^C\psi$ under the interchange of fermions.
We can see  from two component notation\cite{Dreiner:2008tw}
\begin{equation}
\psi=\begin{pmatrix}
\lambda_\alpha\\
\overline{\eta}^{\dot{\alpha}}
\end{pmatrix}
\end{equation}
and 
\begin{equation}
\overline{\psi}^C= (\lambda^{\alpha}, \overline{\eta}_{\dot{\alpha}})
\end{equation}
Then
\begin{equation}
\overline{\psi}^C\psi=\lambda\lambda+\overline{\eta}~\overline{\eta}=\lambda_{\alpha}\lambda_{\beta}\epsilon^{\alpha\beta}+\overline{\eta}_{\dot{\alpha}}~\overline{\eta}_{\dot{\beta}}\epsilon^{\dot{\alpha}\dot{\beta}}
\end{equation}

This is symmetric under interchange of fermions as the fermions anticommute  $\lambda_{\alpha}\lambda_{\beta}=-\lambda_{\beta}\lambda_{\alpha}$.

Therefore the if the fermions have other gauge indices, scalar current bilinear must be in the symmetric part of the tensor product in total gauge representations. 

We can also consider the pseudo-scalar bilinear
\begin{equation}
\overline{\psi}^C\gamma^5 \psi=\lambda\lambda-\overline{\eta}~\overline{\eta}=\lambda_{\alpha}\lambda_{\beta}\epsilon^{\alpha\beta}-\overline{\eta}_{\dot{\alpha}}~\overline{\eta}_{\dot{\beta}}\epsilon^{\dot{\alpha}\dot{\beta}}
\end{equation}

This has the same symmetry property as above.

Now looking at the tensor bi-linear
\begin{equation}
\overline{\psi}^C\sigma^{\mu\nu} \psi=\lambda \sigma^{\mu\nu} \lambda+\overline{\eta} \overline{\sigma^{\mu\nu}}  \overline{\eta}
\end{equation}

We see the bi-linear is  anti-symmetric under interchange of fermions, as $\chi\sigma^m\overline{\sigma^n} \psi=\psi\sigma^n\overline{\sigma^m} \chi$ but is non-zero if the fermions also have SU(2) and SU(3) indices \cite{Wess:1992cp}. This bilinear must be put in an anti-symmetric product of the SU(3)xSU(2) gauge groups.

A fermion bi-linear $\overline{\psi}\psi$ has no special symmetry requirements from the remaining SU(3)xSU(2) gauge groups.

\subsection*{Symmetric and Anti-Symmetric SU(2) contractions}
If a exotic bilinear must form an SU(2) singlet we can study the symmetry properties of the contraction. Symmetric contraction of SU(2) indices of two identical states follows when the states have even numbers of SU(2) indices.

Since contraction of SU(2) indices of two identical exotics with an odd number of indices requires an odd number of epsilon tensors, these are all anti-symmetric contractions

 We give an illustrative example below with the contraction of SU(2) adjoints-the 3 dimensional representation vs SU(2) fundamentals-the 2 dimensional representation both into SU(2) singlets.

\begin{equation}
X^i_jX^k_l \delta_i^l\delta^j_k\rightarrow symmetric ~~~ X_AX_B\epsilon^{AB} \rightarrow antisymmetric
\end{equation}

It follows that every  double product of two representations with an even number of indices the singlet, triplet, quintuplet, undergoes symmetric contraction into a singlet. Every  double product of two representations with an odd number of indices the fundamental, quadruplet, sextuplet, undergoes anti-symmetric contraction into a singlet.

We can note a general property of the tensor product of any two identical SU(2) representations. The product of any two identical SU(2) representations into a must itself be in an odd-dimensional SU(2) representation. Since the total number of SU(2) indices is even-the double product of $X_{i_1..i_n}$ has 2n indices

\begin{equation}
X_{i_1..i_n}X{i_i...i_n}
\end{equation}

any resulting contraction must also leave an even number of indices. Therefor pair production of identical states may be in the singlet, triplet, quintuplets etc SU(2) representations only.

if X is generically multiplies by its conjugate representation
\begin{equation}
X_{i_1..i_n}X^{\dagger i_i...i_n}
\end{equation}

the product similarly must an odd dimensional representation.

.

\subsection{Gluon Fusion}
We will now enumerate exotic operators that result in pair production of exotics from   2--2 process generated by gluon fusion. In this case of bosonic exotics interactions will take the form of  dimension six operators 
\begin{equation}
\frac{1}{\Lambda^2}G_{\mu\nu} G^{\mu\nu} \phi\phi
\end{equation}

In the case of exotic fermions dimension 7 operators take the form 

\begin{equation}
\frac{1}{\Lambda^3}G_{\mu\nu} G^{\mu\nu}\overline{\psi_X}^c{\psi_X}
\end{equation}

We wish to determine which LEX exotic SU(3) quantum numbers and operator structures are accessible through this process.  We turn to the SU(3) tensor product rule for the two SU(3) field strength tensors 
\cite{Slansky:1981yr}

\begin{equation}
    8\otimes 8 = 27 \oplus \overline{10} \oplus 10 \oplus 8 \oplus 8 \oplus 1.
\end{equation}   

This tensor product breaks down into symmetric and antisymmetric parts

\begin{align}
(8\otimes 8)_S \supset 1\oplus 8_s \oplus 27\\
(8\otimes 8)_A \supset 10 \oplus \overline{10}
\end{align}

Where the singlet, symmetric octet and 27-plet are in the symmetric part of the product and the decuplets are in the antisymmetric part of the product.

We will consider which pair produced representations may correspond to each allowed color projection for the two gluon production process. Where the several color projections can involve the same exotic state X, the operators will be mutually orthogonal. In thinking about color contraction and SU(3) tensor product rules for doubly production processes, we used some of the techniques in reference \cite{Wesslen2009}.

\subsection*{multiplication of SU(3) exotics}
We will first consider the SU(3) algebra of "adjoint-like" color-charged exotics. The adjoint of SU(N) has one upper and one lower index: $X^i_j$. Further, the octet representation of SU(3) is self-conjugate, one can make a singlet by taking the tensor product of two color octets. This can be seen in index notation by simply using a delta to contract the upper SU(3) indices of one adjoint with the lower SU(3) indices of a second adjoint, and vice versa: $X^i_j X^k_l \delta^l_i \delta^j_k = X^i_j X^j_i \rightarrow \text{singlet}$.

Expanding on this discussion of SU(3) adjoints, we introduce a class of representations that have an equal number of upper and lower indices: 
\begin{equation}
    X^n_n \supset X, \ X^i_j, \ X^{ij}_{kl}, \ X^{ijk}_{lmo}, ...
\end{equation}
The representations have n upper indices and n lower indices. These representations have dimension of increasing perfect cubes: (1,8,27,64...) or $m^3$, where $m=n+1$, that is m is the number of upper=lower fundamental indices plus one. We will refer to these objects as the perfect cube representations. Just as with the color octet, these representations are all self-adjoint, as one can simply contract the equivalent number of upper and lower indices (e.g. $\phi^{ijk}_{lmn} \phi^{lmn}_{ijk} \rightarrow \text{singlet}$).  Only the self adjoint representation R may be multiplied by themselves and contain a singlet $R \otimes R \supset 1$. 

In a more general sense, we can consider the tensor multiplication of two different prefect cube representations of SU(3). If the first of these has $n$ upper and lower indices, while the second has $m$ upper and lower indices ($n>m$), we find that the tensor product contains, among other representations, all perfect cubes from those with $n+m$ upper and lower indices to those with $n-m$ upper and lower indices:
\begin{equation}
    X_{n}^{n}\otimes X_{m}^{m}\supset (XX)_{n+m}^{n+m}\oplus (XX)_{n+m-1}^{n+m-1}...\oplus (XX)_{n-m}^{n-m} \quad , \quad n>m   .
\end{equation}
In a way this specific form of tensor product   is like to the SU(2) tensor product. our reasoning above can easily be adjusted to the case of $m>n$, where the tensor product contains all perfect cubes from those with $n+m$ upper and lower indices to those with $m-n$ upper and lower indices. Relating this back to our original discussion, we can now easily see that the tensor of two identical perfect cube representations(of dimension $>$ 1) always contains at least a singlet, octet, or 27-plet representation or $R\otimes R \supset 1\oplus 8\oplus 27$.
The singlet is always in the symmetric part of the tensor product. The product always contains an 8. For example (The product $8\otimes 8$ contains $8_s$ and $8_A$. It is known that in the SU(3) tensor product $27\otimes 27 \supset 8_S \oplus 8_A$ \cite{Cougoulic:2025wpl}. This will also be true for the multiplication of higher SU(3) perfect cubes.

In the product $R\otimes R$ there is always an R in the symmetric and antisymmetric parts of the representation. The 27 also appears as the symmetric or antisymmetric contraction. For example in the product $8\otimes8\supset27$, the 27 is a symmetric contraction. In the tensor product $27\otimes 27 \supset$ contains   symmetric, and antisymmetric 27. Higher products will similarly contain both symmetric and anti-symmetric 8 and 27 dimensional representations.

\subsection*{What else Makes a 27}
We would like to find the allowed exotic representations that satisfy the SU(3) tensor product rule
\begin{equation}
X\otimes X  \supset
27 
\end{equation}
We note that a representation where the number of upper and lower indices differ by three can always be contracted with itself into a state of dimension 27.
We demonstrate this in the case of two states that each have three upper and zero lower indices. The antisymmetric $\epsilon$ tensor can contract with one upper index from each tensor, and effectively exchange the pair for a single lower index. Specifically, this contraction of indices can be written as
\begin{equation}
    \phi^{ijk}\phi^{lmn}\epsilon_{kno}\epsilon_{jmp} \rightarrow (\phi\phi)^{il}_{op}.
\end{equation}
Adding pairs of upper and lower indices to each of the initial tensors is irrelevant; a delta can always be used to "eat" the added indices as shown below. 

\begin{equation}
\phi^{i..i_n}_{j..j_n,\alpha\beta\gamma }\phi^{k..k_n}_{l..l_n \alpha' \beta' \gamma'}\delta^l_i..\delta^{l_n}_{i_n}\delta^j_k...\delta^{j_n}_{k_n}\epsilon^{\beta \beta' r}\epsilon^{\gamma \gamma' s}...\rightarrow (\phi\phi)^{rs}_{\alpha\alpha'}
\end{equation}

Additionally, the case where there are three more lower indices than upper indices merely requires the two $\epsilon$ tensors to contain upper indices.

These dimension representations are $m=n+3$ or
\begin{equation}
 dim(n,n+3)=\frac{1}{2}(n+1)(n+4)(2n+5).
 \end{equation}

 or 10, 35, 81 etc.

\subsection*{The 10-plets}.

Finally, we consider which states may be combined to reach an SU(3) 10 or $\overline{10}$, with three upper and no lower indices or no upper and three lower indices, respectively. We will find that the classes of states already discussed are actually the ones needed here, as well. The tensor product of two perfect cube representations(greater than 1 )can always, include be multiplies by one $\epsilon$ tensor, allowing the resulting tensor to have its number of upper and lower indices offset by two. Then, delta's may be used to "eat" the remaining extra indices. As an example, we display the contraction of two tensors which each have two upper and two lower indices:
\begin{equation}
    X^{ij}_{kl} X^{mn}_{op} \epsilon_{imq}\delta^o_j \delta^l_n \rightarrow (XX)_{kpq}.
\end{equation}
Additionally, two states with numbers of upper and lower indices that differ by three can also be combined into a $\overline{10}$ or 10. Specifically, two states that each have three more upper indices than lower indices can be contracted into a $\overline{10}$. Two states with three more lower indices than upper indices can be contracted into a 10. In both cases, three $\epsilon$ tensors are necessary, along with however many delta's are required to "eat" the remaining indices. As an example, we can look to the case of contracting two tensors that have four upper fundamental indices and one lower:
\begin{equation}
    X^{ijkl}_m X^{nopq}_r \epsilon_{ins} \epsilon_{jot} \epsilon_{kpu} \delta^r_l \delta^m_q \rightarrow (XX)_{stu}.
\end{equation}

The representations whose self multiplication included at least one 10 are 8,27,64.. and $\overline{10}$,$\overline{35}$, $\overline{81}$....etc. The representations whose self multiplication included at least one $\overline{10}$ include 8,27,64..  10,35,81...etc.

\subsection*{SU(2) and U(1) charges}
We briefly turn to consider the SU(2) and U(1)$_Y$ charges of the pair produced states. As gluons have hypercharge 0, states pair produced from gluon fusion must also have a hypercharge of 0. 

In principle, the BSM state may have any SU(2) value, as an arbitrarily chosen SU(2) representation, $n$, can always produce a singlet when contracted with itself: $n \otimes n \supset 1$. We will see that we are subject to a selection rules governing the SU(2) and SU(3) contractions due to symmetry considerations

\subsection*{Lorentz Structure}
We may consider what Lorentz structure our operator can have. The gluon field strength tensors are in the $(1,0)\oplus(0,1)$ Lorentz representation. We can determine the allowed spins of exotic bosons by considering the di-gluon tensor product
\begin{equation}
[(1,0)\oplus(0,1)] \otimes [(1,0)\oplus(0,1)] = [(2,0)\oplus(0,2)]\oplus [(1,0)\oplus(0,1)]\oplus 2\cdot(0,0)\oplus2\cdot(1,1) .
\end{equation}

The singlet representation is accessible from and Lorentz representation $[(m,n)\oplus(n,m)]$ where m and n are integers. It is also accessible from representations where (m/2,n/2) for m and n odd  integers.

For example, bosonic exotics can have be in Lorentz representations $(m,0)+(0,m)$ as 
the tensor product
\begin{equation}
[(m,0)\oplus(0,m)] \otimes [(m,0)\oplus(0,m)] \supset [(2,0)\oplus(0,2)]\oplus [(1,0)\oplus(0,1)]\oplus \cdot(0,0).
\end{equation}

We will now discuss some of the color-spin selection rules for the based on the operator symmetry properties.  The gluon bilinear $G_{\mu\nu}G^{\mu\nu}$ is in Lorentz representation (0,0), it places the exotic bi-linear into a spin singlet. Choices of exotic bilinear in increasing spin representation are  $XX, X_{\mu}X^{\mu}, X_{\mu\nu}X^{\mu\nu}$ etc...

The gluon bilinear $G_{\mu\nu}G^{\mu\nu}$ is symmetric under interchange of gluons.
\begin{equation}
G_{\mu\nu}^aG^{\mu\nu b} ~a\leftrightarrow b ~~G_{\mu\nu}^bG^{\mu\nu a}=G_{\mu\nu}^aG^{\mu\nu b}
\end{equation}
Therefore the gluons must be in a symmetric part of the $8\otimes8$ tensor product.\\

The gluon bi-linear $G_{\mu\rho}G^{\rho}_{\nu}$ Requires the exotic bi-linear XX to be in the $(1,1)$ or $(1,0)\oplus(0,1)$ Lorentz representations. Some possible exotic bi-linears are  $X^{\mu}X^{\nu}$ or $X^{\mu\sigma}X^{\nu}_{\sigma}$ for exotic spin-1 particles. 

For X in $(1,0)\oplus(0,1)$ the operator
\begin{equation}
 G_{\mu\rho}G^{\rho}_{\nu} X^{\mu\sigma}X^{\nu}_{\sigma}
\end{equation}
is symmetric under simultaneous exchange of gluon and Lorentz indices. \\

This is the same for the operator with X in the (1/2,1/2) representation
\begin{equation}
 G_{\mu\rho}G^{\rho}_{\nu} X^{\mu}X^{\nu}
\end{equation}
which has a complicated symmetry property.\\

The gluon bi-linear $G_{\mu\nu}G_{\rho\sigma}$ is in the $(2,0)\oplus(0,2)$ representation. A possible exotic bi-linear is them bi-linear $X^{\mu\nu} X^{\rho\sigma}$ where X is in the  $(1,0)\oplus(0,1)$ representation.

The operator
\begin{equation}
G_{\mu\nu}G_{\rho\sigma}  X^{\mu\nu} X^{\rho\sigma}
\end{equation}
is symmetric under gluon exchange. Therefore the gluons must be in the symmetric part of the $8\otimes8$ tensor product.\\

For fermionic operators we will consider various Lorentz structures.  We will consider fermions in the $[(1/2,0)\oplus(0,1/2)]$ representation. Possible Lorentz structures for operators are

For gluon bi-linear in the (0,0) representation
\begin{equation}
G_{\mu\nu}G^{\mu\nu} \overline{\psi}^C\psi 
\end{equation}
where gluon couple to the fermion scalar current. \\

We also have
\begin{equation}
G_{\mu\nu}\tilde{G^{\mu\nu}}\overline{\psi^c}\gamma^5\psi
\end{equation}
that couples to gluons to the fermion pseudo-scalar current.  Both above operators are  symmetric under gluon exchange therefore the gluon color projection must be in the symmetric part of the $8\otimes8$ tensor product.\\

We also have the fermion tensor current operator which contracts the fermions into the $[(1,0\oplus(0,1)]$ Lorentz representation

\begin{equation}
G_{\mu\rho}G_{\rho}^{\nu}\overline{\psi}^c\sigma^{\mu\nu}\psi
\end{equation}

Consider the structure
\begin{equation}
G_{\mu\rho}^a{{G^{\rho}}_{\nu}}^b\sigma^{\mu\nu}
\end{equation}
under  gluon exchange $a\leftrightarrow b$ we have
\begin{align}
G_{\mu\rho}^b{{G^{\rho}}_{\nu}}^a\sigma^{\mu\nu}={G_{\mu}}^{\rho b}{G_{\rho\nu}}^a\sigma^{\mu\nu}  ~~~\mu\leftrightarrow\nu \rightarrow \\
\nonumber {G_{\nu}}^{\rho b}{G_{\rho\mu}}^a\sigma^{\nu\mu}=G_{\mu\rho}^a {G^{\rho b}}_{\nu}\sigma^{\nu\mu}=-G_{\mu\rho}^a{{G^{\rho}}_{\nu}}^b\sigma^{\mu\nu}
\end{align} \\

.  We note that this last operator is actually antisymmetric under gluon exchange, the gluons then must be in an anti-symmetric part of the tensor product $8\otimes8$.\\

Finally we have the tensor current operator 
\begin{equation}
G_{\mu\nu}\overline{\psi}^c\sigma^{\mu\nu}\psi.
\end{equation}
There is only one gluon field strength, so the two fermions mut be contracted into a color octet.

\subsection*{Gluon Fusion Summary}
For bosonic LEX states we now put together the pieces we have been building to construct the dimension 6 scalar operators that include doublet exotic pair production through the di-gluon portal. 

These are operators of the form
\begin{equation}
\frac{1}{\Lambda^2}GGXX
\end{equation}

where X is the exotic particle in $SU(3)\times SU(2)$ representation. The exotics have  have hypercharge Y=0. 
As mentioned above, where exotic states in the same $(SU(3)\times SU(2)\times U(1))$ representation can couple to different Gluon color projections, the resulting dimension 6 operators will be mutually orthogonal.

For completeness we have included all charges of accessible particles, however it is well known that states with Y=0 in even dimensional representations of $SU(2)$ have half integer electric charge.

In the table below we summarize allowed operators for Lorentz representation (0,0) exotic particles $\phi$. The table gives dimension 6 operators for double-exotic production. The first column gives the gluon color contraction. The second column gives the allows SU(3) representations of the exotics. The third column gives the allowed SU(2) representations of the exotics.

\begin{center}
\begin{tabular}{|c|c|c|}
\hline 
\multicolumn{3}{|c|}{$G_{\mu\nu}G^{\mu\nu}\phi\phi$ }\tabularnewline
\hline 
\hline 
gluon contraction & $\phi$SU(3)  & $\phi$ SU(2)\tabularnewline
\hline 
$G_{j}^{i}G_{i}^{j}\rightarrow1$ & 1,8,27 & 1,3..\tabularnewline
\hline 
$G_{j}^{i}G_{i}^{k}\rightarrow8_{s}$ & 8,27.. & 1,3..\tabularnewline
\hline 
$G_{j}^{i}G_{i}^{k}\rightarrow8_{s}$ & 8,27.. & 2,4..\tabularnewline
\hline 
$G_{j}^{i}G_{l}^{k}\rightarrow27$ & 8,27.. & 1,3..\tabularnewline
\hline 
$G_{j}^{i}G_{l}^{k}\rightarrow27$ & 27,64.. & 2,4,..\tabularnewline
\hline 
$G_{j}^{i}G_{l}^{k}\rightarrow27$ & 10,35,81 & 1,3..\tabularnewline
\hline 
$G_{j}^{i}G_{l}^{k}\rightarrow27$ & $\overline{10},\overline{35}$.. & 1,3..\tabularnewline
\hline 
\end{tabular}
\\
Table 1. Dim 6 effective operators resulting in double production of spin-0 exotics from gluon fusion
\end{center}

In the table above only symmetric gluon color contractions in the $8\otimes8$ gluon product are allowed due to the fact that the operators are symmetric under gluon exchange. Since the operator involves identical exotic bosons, it must be symmetric under the total Lorentz,SU(3),SU(2) symmetry group. The exotic bosons must then be contracted symmetrically under the total $SU(3)\times SU(2)$ gauge symmetry group. If there is an antisymetric contraction of exotics under SU(2) there must also be an antisymmetric contraction under SU(3). If there is a symmetric contraction under SU(2) there must also be a symmetric contraction under SU(3). For example, for exotic color octets contracted into a color singlet, the color contraction must be symmetric.  Thus the Su(2) contract must also be symmetric meaning the exotic can only be in an odd dimensional representation of SU(2).  That is, the singlet color projection of the gluons can only reach exotic color particles in perfect cube color representations that are also SU(2) singlets, triplets etc.

The table also applies to the other symmetric Lorentz structures
$G_{\mu\nu}G_{\rho\sigma}  X^{\mu\nu} X^{\rho\sigma}$ \\

In table 2 below we  consider operators involving spin 1 exotic bosons. These operators have gluon Lorentz structure $G_{\mu\rho}G^{\rho\nu}\phi^{\mu\sigma}\phi_{\sigma}^{\nu}$. We see that as opposed to the previous operators there is a more complex selection charge-spin rule. The operator above is symmetric under simultaneous exchange of gluon and Lorentz indices. We can then construct a set of selection rules. If the gluons are contracted into any symmetric part of the color product, then they are are also in the symmetric Lorentz. Then the exotics are in the symmetric Lorentz product. Therefore the they must be in the symmetric part of the total product of $SU(2)_xSU(3)$ tensor product. Therefore they must be in both symmetric or both antisymmetric parts of the SU(2) and SU(3) tensor products.

\begin{center}
\begin{tabular}{|c|c|c|}
\hline 
\multicolumn{3}{|c|}{$G_{\mu\rho}G^{\rho\nu}\phi^{\mu\sigma}\phi_{\sigma\nu}$}\tabularnewline
\hline 
\hline 
gluon contraction & $\phi$SU(3) & $\phi$ SU(2)\tabularnewline
\hline 
$G_{j}^{i}G_{i}^{k}\rightarrow8_{A}$ & 8,27 & 2,4...\tabularnewline
\hline 
$G_{j}^{i}G_{i}^{k}\rightarrow8_{A}$ & 8,27 & 1,3...\tabularnewline
\hline 
$G_{j}^{i}G_{l}^{k}\epsilon_{ikm}\rightarrow10$ & 8,27.. & 1,3...\tabularnewline
\hline 
$G_{j}^{i}G_{l}^{k}\epsilon^{jlm}\rightarrow\overline{10}$ & 8,27.. & 1,3...\tabularnewline
\hline 
$G_{j}^{i}G_{l}^{k}\epsilon_{ikm}\rightarrow10$ & 10,35,81 & 1,3...\tabularnewline
\hline 
$G_{j}^{i}G_{l}^{k}\epsilon^{jlm}\rightarrow\overline{10}$ & $\overline{10},\overline{35}$.. & 1,3...\tabularnewline
\hline 
\hline 
\multicolumn{3}{|c|}{$G_{\mu\rho}G^{\rho\nu}\phi^{\mu\sigma}\phi_{\sigma\nu}$}\tabularnewline
\hline 
\hline 
gluon contraction & $\phi$SU(3) & $\phi$ SU(2)\tabularnewline
\hline 
$G_{j}^{i}G_{i}^{j}\rightarrow1$ & 1,8,27 & 1,3..\tabularnewline
\hline 
$G_{j}^{i}G_{i}^{k}\rightarrow8_{s}$ & 8,27.. & 1,3..\tabularnewline
\hline 
$G_{j}^{i}G_{i}^{k}\rightarrow8_{s}$ & 8,27.. & 2,4..\tabularnewline
\hline 
$G_{j}^{i}G_{l}^{k}\rightarrow27$ & 8,27.. & 1,3..\tabularnewline
\hline 
$G_{j}^{i}G_{l}^{k}\rightarrow27$ & 27,64.. & 2,4,..\tabularnewline
\hline 
$G_{j}^{i}G_{l}^{k}\rightarrow27$ & 10,35,81 & 1,3..\tabularnewline
\hline 
$G_{j}^{i}G_{l}^{k}\rightarrow27$ & $\overline{10},\overline{35}$$ $.. & 1,3..\tabularnewline
\hline 
\end{tabular} \\
Table 2. Dim 6 effective operators resulting in double production of spin-1 exotic particles from gluon fusion.
\end{center}

If the gluons are in the antisymmetric part of the $8\otimes 8$ tensor product they must also be in the antisymmetric part of the Lorentz product. Therefore the exotics must be in the antisymmetric part of the Lorentz product and they must be in SU(3) and SU(2) contractions with opposite symmetry. 


\subsection*{Fermionic LEX states and Gluon Fusion}

We can summarize results for double-exotic production for fermionic LEX states
below. Again we assign all fermions below hypercharge Y=0.  

For the operators involving the fermion scalar current we summarize allowed operators in the table.  The first column gives the color contraction of the gluons, the second and third columns give the allowed SU(2) and SU(3) quantum numbers of the exotic fermions.

\begin{center}
\begin{tabular}{|c|c|c|}
\hline 
\multicolumn{3}{|c|}{$G_{\mu\nu}G^{\mu\nu}\overline{\psi}^{c}\psi$}\tabularnewline
\hline 
\hline 
gluon contraction & $\psi$SU(3) & $\psi$ SU(2)\tabularnewline
\hline 
$G_{j}^{i}G_{i}^{j}\rightarrow1$ & 1,8,27 & 1,3\tabularnewline
\hline 
$G_{j}^{i}G_{i}^{k}\rightarrow8_{s}$ & 8,27.. & 1,3..\tabularnewline
\hline 
$G_{j}^{i}G_{i}^{k}\rightarrow8_{s}$ & 8,27.. & 2,4..\tabularnewline
\hline 
$G_{j}^{i}G_{l}^{k}\rightarrow27$ & 8,27.. & 1,3..\tabularnewline
\hline 
$G_{j}^{i}G_{l}^{k}\rightarrow27$ & 27,64.. & 2,4,..\tabularnewline
\hline 
$G_{j}^{i}G_{l}^{k}\rightarrow27$ & 10,35 & 1,3..\tabularnewline
\hline 
$G_{j}^{i}G_{l}^{k}\rightarrow27$ & $\overline{10},\overline{35}$.. & 1,3..\tabularnewline
\hline 
\end{tabular}
\\
Table 3. Dimension 7 operators that lead to double production of exotic fermions from gluon fusion. These operators involve the fermion scalar current 
\end{center}

The table above also applies to the operators involving the pseudo-scalar fermion current of the form $G_{\mu\nu}\tilde{G^{\mu\nu}}\overline{\psi}^c\gamma^5\psi$.

Since the gluon bi-linear is symmetric under exchange of gluons only the symmetric parts of the $8\otimes 8 $ tensor product are accessed. Further, due to considerations about the fermion bilinear, the fermions are in the symmetric product of the SU(3)xSU(2) contractions. If the SU(2) contraction is symmetric, the SU(3) contraction must also be. If the SU(2) contraction is anti-symmetric the SU(3) contraction must also be antisymmetric.

\
We also consider operators involving the fermion tensor current and two gluon field strength tensors below.

\begin{center}
\begin{tabular}{|c|c|c|}
\hline 
\multicolumn{3}{|c|}{$G_{\mu\rho}G^{\rho\nu}\overline{\psi}^{c}\sigma^{\mu\nu}\psi$}\tabularnewline
\hline 
\hline 
gluon contraction & $\psi$SU(3) & $\psi$ SU(2)\tabularnewline
\hline 
$G_{j}^{i}G_{i}^{k}\rightarrow8_{A}$ & 8,27..$ $ & 1,3..\tabularnewline
\hline 
$G_{j}^{i}G_{i}^{k}\rightarrow8_{A}$ & 8,27.. & 2,4..\tabularnewline
\hline 
$G_{j}^{i}G_{l}^{k}\epsilon_{ikm}\rightarrow10$ & 8,27..$ $ & 1,3..\tabularnewline
\hline 
$G_{j}^{i}G_{l}^{k}\epsilon^{jlm}\rightarrow\overline{10}$ & 8,27..$ $ & 1,3..\tabularnewline
\hline 
$G_{j}^{i}G_{l}^{k}\epsilon_{ikm}\rightarrow10$ & 10,35..$ $ & 1,3..\tabularnewline
\hline 
$G_{j}^{i}G_{l}^{k}\epsilon^{jlm}\rightarrow\overline{10}$ & $\overline{10},\overline{35}$.. & 1,3..\tabularnewline
\hline 
\end{tabular}
\\
Table 4. Dimension 7 operators that lead to double production of exotic fermions from gluon fusion. These operators involve the fermion tensor current 
\end{center}

Recall that in this case the operator is antisymmetric under the interchange of gluons. Therefore the gluons must be contracted only in the  antisymmetric part of the $8\otimes 8$ tensor product.  In addition the operator is antisymmetric under the interchange of the two exotic fermions. Therefor the fermions must be in an antisymmetric product of $SU(3)\times SU(2)$ total symmetry groups.  The product of 8,27 etc into an octet can be symmetric or antisymmetric. In the case of symmetric contraction, SU(2) indices should be contracted anti-symmetrically. Therefore the SU(2) representations should be even in number.  If the SU(3) contraction into an octet is antisymmetric under interchange, then the SU(2) contraction should be symmetric. Therefore the SU(2) representations must be odd numbered. Antisymmetric contraction of two exotic color octets,into a decuplet requires symmetric contraction of sU(2) indices.  Similarly, antisymmetric contraction of exotic 10,35 etc into a decuplet also requires symmetric contraction of SU(2) indices.

For fermions, we also have a magnetic moment type operator that couples the tensor current-in the $(1,0)\oplus(0,1)$ Lorentz representation, to a single gluon field strength tensor. The operators are below

\begin{center}
\begin{tabular}{|c|c|c|}
\hline 
\multicolumn{3}{|c|}{$G_{\mu\nu}\overline{\psi^{c}}\sigma^{\mu\nu}\psi$}\tabularnewline
\hline 
\hline 
gluon contraction & $\psi$ SU(3) & $\psi$ SU(2)\tabularnewline
\hline 
$G_{j}^{i}\rightarrow8$ & 8,27,64 & 1,3\tabularnewline
\hline 
$G_{j}^{i}\rightarrow8$ & 8,27,64 & 2,4\tabularnewline
\hline 
\end{tabular}
\\
Table 5. Dimension 5 operators that lead to double production of exotic fermions from gluon fusion-or quark fusion/ These operators involve the fermion tensor current
\end{center}

In this case, the exotic fermions SU(3) tensor product  must yield a color octet.  The allowed exotic representations are 8,27,64 etc.  Each of these exotics can contract symmetrically or antisymmetrically to an octet. Since the tensor current is antisymmetric under fermion interchange, the operator must me antisymmetric under SU(3) xSU(2) tensor products of exotic fermions. IF the SU(3) contraction is antisymmetric the SU(2) contraction must be symmetric and vice versa.

\subsection{Quark Fusion}
We next turn our attention to operators that describe 2--2 quark fusion processes for exotic double production. In this case, we are interested in dimension five or six operators of form
\begin{equation}
\frac{1}{\Lambda}\overline{Q}Q \phi\phi ~~~~\frac{1}{\Lambda}\overline{Q^c}Q \phi\phi
\end{equation}
for exotic scalars double production, and dimension 6 operators of the form
\begin{equation}
\frac{1}{\Lambda^2}\overline{Q}Q \overline{\psi^c}\psi ~~~~\frac{1}{\Lambda^2}\overline{Q^c}Q \overline{\psi^c}\psi
\end{equation}

for exotic fermion double production.

\subsection*{Color Representations}
We first examine the color-structure of the quark fusion operators for double-production of exotics. We have two options for quark bi-linears in our quark fusion processes. One is $\overline{q}q$ and the other is $\overline{q^c}q$.

The contraction of quark indices in the first of these options, $\overline{q}q XX$, follows the SU(3)tensor product 
\begin{equation}
3\otimes\overline{3} = 1\oplus 8 
\end{equation}

The quarks in the second operator form  $\overline{q^c}q XX$ follow the SU(3) tensor product

\begin{equation}
3\otimes 3 = \overline{3} \oplus 6. 
\end{equation}

Considering the color contractions of the lower operator, We must find the exotic r representations such that$ X\otimes X\supset \overline{3}$. This condition is satisfied if X has a number of upper indices that is one greater than its number of lower indices.
\begin{equation}
X^{n+1}_n  
\end{equation}
These representation are SU(3) 3,15..etc

The double tensor product multiplication requires one $\epsilon$ tensor, with lower indices, and however many delta contractions are required to "eat" extra remaining indices. For example, we have
\begin{equation}
    X^{ij}_k X^{lm}_n \epsilon_{ilr} \delta^{k}_m \delta^n_j \rightarrow (XX)_r.
\end{equation}

We now consider the tensor product $X\otimes X\supset 6$. The SU(3) sextet representation has two upper and no lower indices. Just as the anti-fundamental, the sextet representation may be achieved by the multiplication of two identical tensors that each have one more upper index than lower index.
In this case, no $\epsilon$ tensors are required, and the number of lower indices in one of the starting tensors dictates the number of delta contractions needed. For example, in the case of three upper indices we have
\begin{equation}
    X^{abc}_{de} X^{ijk}_{lm}\delta^d_j \delta^e_k \delta^l_b \delta^m_c \rightarrow (XX)^{ai}
\end{equation}
We also find a second option to obtain the SU(3) sextet representation. In this case, we can contract two identical tensors that each have two more lower indices than upper indices. 

\begin{equation}
X^{n}_{n+2}  
\end{equation}
These are representations $\overline{6},\overline{24}$ etc, 
This would require two epsilon matrices with upper indices, along with a number of delta contractions to eat the number of upper indices on one of the initial tensors. The simplest example these is
\begin{equation}
    X_{ij}X_{kl} \epsilon^{ikm} \epsilon^{jln} \rightarrow (XX)^{mn}.
\end{equation}

\subsection*{SU(2) and U(1) representations in quark fusion double exotic production}

Finally, we turn our attention to the SU(2) and U(1)$_Y$ charges that are allowed. We start by considering the initial state of one left-handed quark and one right-handed quark. In this case, the final states must be placed into an SU(2) doublet. However, it is not possible to combine two states with identical SU(2) charge into a doublet. As such, interactions involving only a left-handed quark, a right handed quark, and two identically charged BSM states are not allowed. In order to consider this type of process, one or more additional SM or BSM states would have to be included. 

For right handed u and d quarks, there are 8 possible quark bi-linears. Bi-linears $\overline{u}u$ and $\overline{d}d$ require the exotic particles X have hypercharge Y=0. The bi-linear XX must be in an SU(2) singlet.

Quark bi-linears  $\overline{u}d$ and $\overline{d}u$ have hypercharges Y=-1 and Y=+1 respectively. The exotics X must have hypercharge $\pm 1/2$

Quark bi-linear  $\overline{u^c}u$ requires exotics X to have hypercharge 2/3. Bilinear $\overline{d^c}d$ requires X to have hypercharge -1/3. Quark bi-linears $\overline{d^c}u$ and $\overline{u^c}d$ and require exotic X to have hypercharge 1/6.

\subsection*{Lorentz Structures}
In our quark fusion processes can consider various Lorentz structures. Here we have the familiar fermion bilinears $\overline{q}\Gamma q$ where we may have scalar, pseudoscalar, vector and tensor currents.

 For bosonic exotics we will consider scalar and tensor current operators. In the scalar current operators, the exotic bi-linear must be in a spin 0 state. Thus for increasing spin of bosons X we have operators
 \begin{equation}
 \overline{q}qXX,  \overline{q}qX_{\mu}X^{\mu}, \overline{q}qX_{\mu\nu}X^{\mu\nu}
 \end{equation}
 and so on for exotics in the (0,0), (1/2,1/2), $[(1,0)\oplus (0,1)]$...representations.  Each of these operators is symmetric under exotic exchange.

 We can also consider the tensor current operator. Tensor currents will couple to exotics X in representation R such that $R\otimes R\supset [(1,0)\oplus (0,1)]$ for example
 \begin{equation}
 \overline{q}\sigma^{\mu\nu}qX_{\mu\rho}X^{\rho}_{\nu}, 
 \end{equation}
 For exotic Lorentz representation $[(1,0)\oplus (0,1)]$. 

 For fermionic exotics we may generally have dimension 6 operators of Lorentz structure
 \begin{equation}
 \overline{q}\Gamma q\overline{\psi^c}\Gamma\psi, ~~ \overline{q}\Gamma \psi\overline{\psi^c}\Gamma q
 \end{equation}

 We have already discussed the symmetry properties of the scalar, pseudo-scalar and tensor fermion currents that involve $\overline{psi^c}\psi$. Here we also note that the vector current  
 \begin{equation}
 \overline{\psi^c}\gamma^{\mu}\psi=
 \lambda_i \sigma \overline{\eta_j} + \lambda_j \overline{\sigma} \overline{\eta_i}
\end{equation}
where the indices i and j stand in for any SU(2) and SU(3) indices the particle may have. We see this bilinear is antisymmetric in the group indices i and j, thus contractions of the total $SU(3)\times SU(2)$ quantum numbers must be anti-symmetric, as we saw for the tensor current.  

 \subsection*{Exotic Boson Double Production from Quark Fusion}

Below we synthesize results in the table for operators with scalar exotics. This table contains operators with the the scalar quark current through the operator form $\overline{q}q\phi\phi$. In the table below the exotic scalars have hypercharge Y=0.

\begin{center}
\begin{tabular}{|c|c|c|c|}
\hline 
\multicolumn{4}{|c|}{$\overline{u}u\phi\phi$ $\overline{d}d\phi\phi$}\tabularnewline
\hline 
\hline 
quark contraction & $SU(3)$ & $SU(2)$ & $ $ Y\tabularnewline
\hline 
$\overline{q}^{i}q_{i}\rightarrow1$ & 1,8,27 & 1,3,5 & \multirow{3}{*}{0}\tabularnewline
\cline{1-3} \cline{2-3} \cline{3-3} 
$\overline{q}^{i}q_{i}\rightarrow8$ & 8,27 & 1,3,5 & \tabularnewline
\cline{1-3} \cline{2-3} \cline{3-3} 
$\overline{q}^{i}q_{i}\rightarrow8$ & 8,27 & 2,4, & \tabularnewline
\hline 
\end{tabular}
\\
Table 6. Operators leading to the double production of exotic spin 0 bosons from quark fusion of same type quark anti-quark processes.
\end{center}

Since the operators must be symmetric under interchange of exotic bosons, the total $SU(3)\times SU(2)$ contraction must be symmetric under boson interchange. If the particles are in a symmetric contraction of SU(3) indices they should also be symmetric under SU(2) contraction. If the SU(3) contraction is antisymmetric under interchange, the SU(2) contraction should also be antisymmetric.

We have a similar results for the quark bi-linears $\overline{u}d$ and $\overline{d}u$ except, as noted before the exotic hypercharge will be $Y=1/2$.

In the Table 7 we have operators involving a scalar quark current and scalar exotic bosons. The operators have the form $\overline{q^c}q\phi\phi$ with up type quarks. In the operators below, the exotic scalar must have hypercharge 2/3.

\begin{center}
\begin{tabular}{|c|c|c|c|}
\hline 
\multicolumn{4}{|c|}{$\overline{u}^{c}u\phi\phi$ }\tabularnewline
\hline 
\hline 
quark contraction & $SU(3)$ & $SU(2)$ & Y\tabularnewline
\hline 
$\overline{q}_{i}q_{j}\rightarrow6$ & $3,15$.. & 1,3.. & \multirow{2}{*}{2/3}\tabularnewline
\cline{1-3} \cline{2-3} \cline{3-3} 
$\overline{q}_{i}q_{j}\rightarrow6$ & $\overline{6},\overline{24}$.. & 1,3.. & \tabularnewline
\hline 
\end{tabular}
\\
Table 7. Operators leading to the double production of exotic spin 0 bosons from quark fusion of same up-type quark anti-quark conjugate processes
\end{center}

Since the fermions in the bi-linear are themselves identical we find the operator will itself vanish unless the color contraction between fermions is symmetric under fermion interchange. We may thus not contract the fermions into a triplet.    Contraction of exotics into a sextet is symmetric under exotic interchange. Therefore SU(2) contractions must also be symmetric. This limits SU(2) representations to those odd in dimension. \\

Similarly, we can couple to the quark bi-linear $\overline{d}^{c}d$ to the exotic scalars. In that case the above arguments about SU(3) and SU(2) representation are the same. The exotic hyper-charge in this case is Y=-1/3.

\begin{center}
\begin{tabular}{|c|c|c|c|}
\hline 
\multicolumn{4}{|c|}{$\overline{d}^{c}d\phi\phi$}\tabularnewline
\hline 
\hline 
quark contraction & $SU(3)$ & $SU(2)$ & Y\tabularnewline
\hline 
$\overline{q}_{i}q_{j}\rightarrow6$ & $3,15$.. & 1,3.. & \multirow{2}{*}{-1/3}\tabularnewline
\cline{1-3} \cline{2-3} \cline{3-3} 
$\overline{q}_{i}q_{j}\rightarrow6$ & $\overline{6},\overline{24}$.. & 1,3.. & \tabularnewline
\hline 
\end{tabular}
\\

Table 8 Operators leading to the double production of exotic spin 0 bosons from quark fusion of same down-type quark anti-quark conjugate processes
\end{center}

Finally we can operators can involve  quark bi-linears $\overline{u}^{c}d$ and $\overline{d}^{c}u$. In this case the exotic hypercharge must be Y=1/3 . Exotic representations are given in the table below

\begin{center}
\begin{tabular}{|c|c|c|c|}
\hline 
\multicolumn{4}{|c|}{$\overline{u}^{c}d\phi\phi$ , $\overline{d}^{c}u\phi\phi$}\tabularnewline
\hline 
\hline 
quark contraction & $SU(3)$ & $SU(2)$ & Y\tabularnewline
\hline 
$\overline{q_{i}}q_{j}\epsilon^{ijk}\rightarrow\overline{3}$ & $3,15$.. & 2,4.. & \multirow{3}{*}{1/3}\tabularnewline
\cline{1-3} \cline{2-3} \cline{3-3} 
$\overline{q}_{i}q_{j}\rightarrow6$ & $3,15$.. & 1,3.. & \tabularnewline
\cline{1-3} \cline{2-3} \cline{3-3} 
$\overline{q}_{i}q_{j}\rightarrow6$ & $\overline{6},\overline{24}$.. & 1,3.. & \tabularnewline
\hline 
\end{tabular}
\\
Table 9 Operators leading to the double production of exotic spin 0 bosons from quark fusion of opposite type  quark anti-quark conjugate processes
\end{center}

With two different types of quarks we no longer have a selection rule about the quark SU(3) tensor product. Since the contraction of two exotics into an anti-fundamental is antisymmetric under exotic interchange, the SU(2) contraction but also be antisymmetric. This limits exotics to those of even dimensional representation.

\subsection*{Double Production of Exotic Fermions}
We now consider operators which lead to the double production of exotic fermions from quark fusion. We consider operators of the general form
$\frac{1}{\Lambda^2}\overline{q}q\overline{\psi^c}\psi$.
As seen in the previous section there are some additional selection rules on operators involving identical fermions in the bilinear $\overline{\psi^c}\psi$.\\

We first consider the operator $\overline{u}u\overline{\psi^{c}}\psi$. Here the exotic fermion hypercharge is Y=0. The table below gives allowed exotics operators

First we have 
\begin{center}
\begin{tabular}{|c|c|c|c|}
\hline 
\multicolumn{4}{|c|}{$\overline{u}u\overline{\psi^{c}}\psi$ }\tabularnewline
\hline 
\hline 
quark contraction & $SU(3)$ & $SU(2)$ & Y\tabularnewline
\hline 
$\overline{q}^{i}q_{i}\rightarrow1$ & 1,8,27 & 1,3,5 & \multirow{3}{*}{0}\tabularnewline
\cline{1-3} \cline{2-3} \cline{3-3} 
$\overline{q}^{i}q_{i}\rightarrow8$ & 8,27 & 1,3,5 & \tabularnewline
\cline{1-3} \cline{2-3} \cline{3-3} 
$\overline{q}^{i}q_{i}\rightarrow8$ & 8,27 & 2,4, & \tabularnewline
\hline 
\end{tabular}
\\
Table 10. Operators leading to double production of exotic fermions from up anti-up quark fusion
\end{center}

The above table also applies to operators of the form  $\overline{d}d\overline{\psi^{c}}\psi$ . and operators $\overline{d}\gamma^5 d\overline{\psi^{c}}\gamma^5 \psi$
and $\overline{u}\gamma^5 u\overline{\psi^{c}}\gamma^5 \psi$. Above the total product of SU(3) and SU(2) contractions of the exotic fermion must be symmetric.\\

We now consider operators which couple to the quark bilinear $\overline{u}^{c}u$. We see the exotic fermions must have hypercharge 2/3.

\begin{center}
\begin{tabular}{|c|c|c|c|}
\hline 
\multicolumn{4}{|c|}{$\overline{u}^{c}u\overline{\psi^{c}}\psi$}\tabularnewline
\hline 
\hline 
quark contraction & $SU(3)$ & $SU(2)$ & Y\tabularnewline
\hline 
$\overline{q}_{i}q_{j}\rightarrow6$ & $3,15$.. & 1,3.. & \multirow{2}{*}{2/3}\tabularnewline
\cline{1-3} \cline{2-3} \cline{3-3} 
$\overline{q}_{i}q_{j}\rightarrow6$ & $\overline{6},\overline{24}$.. & 1,3.. & \tabularnewline
\hline 
\end{tabular}
\\
Table 11. Operators leading to double production of exotic fermions from up anti-up conjugate  quark fusion
\end{center}

From symmetry arguments, we require symmetric contraction of the quarks into a sextet. We also require that the product os SU(2) and SU(3) contractions of the exotic fermion be symmetric.

Similar symmetry arguments above apply to the operator that contains down quarks.

\begin{center}
\begin{tabular}{|c|c|c|c|}
\hline 
\multicolumn{4}{|c|}{$\overline{d}^{c}d\overline{\psi^{c}}\psi$}\tabularnewline
\hline 
\hline 
quark contraction & $SU(3)$ & $SU(2)$ & Y\tabularnewline
\hline 
$\overline{q}_{i}q_{j}\rightarrow6$ & $3,15$.. & 1,3.. & \multirow{2}{*}{-1/3}\tabularnewline
\cline{1-3} \cline{2-3} \cline{3-3} 
$\overline{q}_{i}q_{j}\rightarrow6$ & $\overline{6},\overline{24}$.. & 1,3.. & \tabularnewline
\hline 
\end{tabular}
\\
Table 12. Operators leading to double production of exotic fermions from down anti-down conjugate  quark fusion
\end{center}

Finally we write the operators which contain the quark bi-linears 
$\overline{u}^{c}d$ and $\overline{d}^{c}u$. Exotic fermions in these operators will have hypercharge Y=1/3.

\begin{center}
\begin{tabular}{|c|c|c|c|}
\hline 
\multicolumn{4}{|c|}{$\overline{u}^{c}d\overline{\psi^{c}}\psi$ , $\overline{d}^{c}u\overline{\psi^{c}}\psi$}\tabularnewline
\hline 
\hline 
quark contraction & $SU(3)$ & $SU(2)$ & Y\tabularnewline
\hline 
$\overline{q_{i}}q_{j}\epsilon^{ijk}\rightarrow\overline{3}$ & $3,15$.. & 2,4.. & \multirow{3}{*}{1/3}\tabularnewline
\cline{1-3} \cline{2-3} \cline{3-3} 
$\overline{q}_{i}q_{j}\rightarrow6$ & $3,15$.. & 1,3.. & \tabularnewline
\cline{1-3} \cline{2-3} \cline{3-3} 
$\overline{q}_{i}q_{j}\rightarrow6$ & $\overline{6},\overline{24}$.. & 1,3.. & \tabularnewline
\hline 
\end{tabular}\\
Table 13. Operators leading to double production of exotic fermions from opposite-type quark anti-quark-conjugate  fusion
\end{center}

Again in the above table since the quarks are different they do not require symmetric contraction into sextet, but have an additional color contraction.

\section{Particle Triple Production}
We will also consider the triple production of exotic SU(3)-charged states in 2--3 hadronic processes. Here we will study processes in which two standard model particles produce 3 of the same exotic states. We are thus looking for operators which will produce the triple production process
\begin{equation}
SM_1 SM_2 \rightarrow XXX
\end{equation}

Triple production of bosonic exotics can happen at dimension 6 or 7.  The relevant processes at dimension 7 is gluon fusion through operators of the form 
\begin{equation}
\frac{1}{\Lambda^3} GGXXX
\end{equation}
where G are the gluon field strength tensors.

We may also find dimension 6 operators involving quark fusion
\begin{equation}
\frac{1}{\Lambda^2} \overline{q}qXXX
\end{equation}

Triple production of exotic fermions will only happen at dimension 8. It will not be the focus of this work, but we will discuss the lowest dimensional effective operator which allows for the process in this section.

\subsection{Gluon Fusion}
As in the case of pair production, we can consider the different modes through which 3 identical colored states may be generated. We will now study the charge and Lorentz structure of the operators

\subsection*{Color Structure in gluon fusion} 
As before, we look to the the different color representations that can be reached through the contraction of two SU(3) field strength tensors (1, 8, 10, 27). We need to find which SU(3) charges can appear in a triple tensor product in order to reach these representations.

\subsubsection*{Color Singlet}

We begin by examining the color singlet representation. Interestingly, this does not allow us to restrict the list of allowed SU(3) charges in any way. Specifically, three of any state can always be put into a singlet. Another way to state this is that two of any state can always be put into its own anti-representation. Consider the triple product of any exotic $X\otimes X \otimes X$. For each index we may perform the contraction
\begin{equation}
X^aX^bX^c\epsilon_{abd}\rightarrow (XX)_dX^c
\end{equation}

So that any pair of raised indices can become a single lowered index. therefore $ X\otimes X \supset \overline{X}$ and we can always form at least one singlet.

Products with m upper and 0 lower indices (or the reverse) always require m epsilon contractions in order to produce a singlet. Thus the triple products $3\otimes3\otimes3\rightarrow 1$ is antisymmetric under interchange of the first two triplets.  The triple product of sextets that requires 2 epsilons on the same X's is symmetric under interchange.

Consider representation that have the same number of upper and lower indices. We may thus always contract pairs of upper and lower indices to form a singlet.   Perfect cube representations where $dim(X)=m^3$ allow both symmetric and antisymmetric singlet contractions of color indices. For example the tensor product $8\otimes 8 \otimes 8$ contains two singlets, one that is totally anti symmetric under interchange of octets, and one that is totally symmetric. Triple products of higher perfect cube representations will contain both a symmetric and antisymmetric singlet.

\subsubsection*{8 and 27}

To examine the octet and 27-plet representations of SU(3), we again draw on the fact that two of any representation can always be put into its own anti-representation. Once this contraction between the initial two states has been achieved, it merely requires one less delta contraction than was required in the singlet case to place the triple product into an octet. For example if X is a color triplet we have
\begin{equation}
X^aX^bX^c\epsilon_{abd}, 
\end{equation}
 For higher tensor products remaining indices may be contracted by deltas. All representations greater in dimension than  a color singlet may be combined into a color octet,
 and in general
 
 \begin{equation}
X^{i_1..i_m}_{j_1...j_n} X^{i_1...i_m}_{j_1...j_n} X^{i_1...i_m}_{j_1...j_n} \rightarrow (XX)^{k_1...k_n}_{l_1...l_m}X^{i_1...i_m}_{j_1...j_n}\delta^{k_1}_{j_1}...\delta^{k_n}_{j_n}\delta^{i_1}_{l_1}..\delta^{i_{m-1}}_{l_{m-1}}
\end{equation}

Similarly, if one uses two less delta contractions than in the singlet case, the result will be the 27-plet representation. All triple products of representations of dimension larger than 3 contain a color 27-plet.

Finally, we consider how three identical SU(3) states may combine into a 10-plet. We find that three states of any color charge, except for those that are SU(3) singlets or anti-fundamentals, can be combined into a 10-plet.
The 10-plets have 3 upper indices and zero lower indices or vice versa. We can see that multiplying three fundamentals gives a decuplet.  Therefore for an exotics with m upper indices and n lower $X^{i_1..i_m}_{j_1...j_n} X^{i_1...i_m}_{j_1...j_n}$
the triple product can always leave out three total upper or lower indices(one from each X) while completely contracting all the others.

\subsection*{SU(2) and U(1)}
Just as in Section 2, the hypercharge of any state triply produced through gluon fusion must also be zero. In examining SU(2) charge, we find that the tensor product of the first two states must be in the state's original representation. If this is the case, then it can contract with itself an additional time in order to make an electroweak singlet. We know that this is only possible for odd-numbered representations of SU(2). 

`We must now determine the symmetry properties of the contraction. For example, consider contractions SU(2) triplets into an Su(2) singlet
\begin{align}
\begin{split}
    X_{ab}X_{cd}X_{ef} &\epsilon^{ac} \epsilon^{be} \epsilon^{df} = \\
    &X_{11}X_{21}X_{22} - X_{11}X_{22}X_{21} - X_{12}X_{21}X_{12} + X_{12}X_{22}X_{11}  \\
    &- X_{21}X_{11}X_{22} + X_{21}X_{12}X_{21} + X_{22}X_{11}X_{12} - X_{22}X_{12}X_{11} 
    \end{split}
\end{align}
where we have suppressed SU(3) indices. This expression is antisymmetric in the scalar fields.
We note that each time the SU(2) representation increases by two, three additional $\epsilon$ matrices will be required. As such, the $2n+1$ representations of SU(2) where $n$ is an odd integer require an odd number of $\epsilon$ matrices, and are thus odd in the scalar fields resulting in an antisymmetric contraction. When $n$ is even, the $2n+1$ representation result will be symmetric;representation with symmetric contraction  have SU(2) charges 1, 5, 9, etc.

If the scalars are in a representation that is totally anti-symmetric under SU(2) contraction, they must also be totally antisymmetric under SU(3) contraction.  If the scalars are in a representation that is symmetric under SU(2) contraction, they must also be totally symmetric under SU(3) contraction.  In general we must take care as in general in SU(3) the space of $R \otimes R \otimes R$ the tensor product will break into 4 distinct parts. A part that is totally symmetric under interchange, a part that is totally symmetric and 2 orthogonal parts of mixed symmetry\cite{Itin_2021}. In the SU(2) tensor products we want, the singlet is always in the symmetric or antisymmetric products. In finding the the SU(3) contractions of our triple product we must separate out the contractions of mixed symmetry.

\subsection*{$GG\rightarrow\phi\phi\phi$}

Below we have created a table that shows the operators involved in exotic scalar triple production from gluon fusion. The triply-produced exotic is in the (0,0) scalar Lorentz representation.  The first column of the table shows the gluon color contraction.  The second column gives the possible SU(3) representations of the exotic $\phi$. The third column gives the SU(2) representation of $\phi$. The last column states the exotic hyper-charge-in this case Y=0.

\begin{center}
\begin{tabular}{|c|c|c|c|}
\hline 
\multicolumn{4}{|c|}{$G_{\mu\nu}G^{\mu\nu}\phi\phi\phi$}\tabularnewline
\hline 
\hline 
gluon contraction & $\phi$SU(3) & $\phi$ SU(2) & $\phi$ Y\tabularnewline
\hline 
$G_{j}^{i}G_{i}^{j}\rightarrow1$ & 1,6,15' & 1,5,9 & \multirow{8}{*}{0}\tabularnewline
\cline{1-3} \cline{2-3} \cline{3-3} 
$G_{j}^{i}G_{i}^{j}\rightarrow1$ & 3,10,15 & 3,7 & \tabularnewline
\cline{1-3} \cline{2-3} \cline{3-3} 
$G_{j}^{i}G_{i}^{j}\rightarrow1$ & 8,27 & 1,5,9 & \tabularnewline
\cline{1-3} \cline{2-3} \cline{3-3} 
$G_{j}^{i}G_{i}^{j}\rightarrow1$ & 8,27 & 3,7 & \tabularnewline
\cline{1-3} \cline{2-3} \cline{3-3} 
$G_{j}^{i}G_{i}^{k}\rightarrow8_{s}$ & 8,27 & 3,7 & \tabularnewline
\cline{1-3} \cline{2-3} \cline{3-3} 
$G_{j}^{i}G_{i}^{k}\rightarrow8_{s}$ & 8,27. & 1,5,9 & \tabularnewline
\cline{1-3} \cline{2-3} \cline{3-3} 
$G_{j}^{i}G_{l}^{k}\rightarrow27$ & 27,64..$ $ & 3,7 & \tabularnewline
\cline{1-3} \cline{2-3} \cline{3-3} 
$G_{j}^{i}G_{l}^{k}\rightarrow27$ & 27,64..$ $ & 1,5,9 & \tabularnewline
\hline 
\end{tabular}
\\
Table 14. Operators for exotic spin 0 scalar triple production from gluon fusion
\end{center}

We can see that there are several selection rules in effect. First there are the color-spin selection rules for the initial gluon color projection.  Because the gluon bi-lnear is in a symmetric product due to Lorentz structure (as we discussed in the previous section) we must access the symmetric gluon color projections.  We may then find the SU(3) and SU(2) quantum numbers of exotics which are triply produced in the correct color representation.  The total product must be symmetric under $SU(3)\times SU(2)$ contractions. As we discussed above, the exotics must be in an SU(2) singlet.  Our only options are totally symmetric or totally antisymmetric contraction. Thus SU(3) contractions must be totally symmetric or antisymmetric.  If the SU(2) contraction is antisymmetric so must be the SU(3) contraction and vice versa. We do not allow mixed symmetry contractions of SU(3) representation. For example, three SU(3) 3's may be anti-symmetrically contracted into a singlet, therefore the SU(2) representation must be a 3,7 etc.  The 6 of SU(3) may be symmetrically contracted into a singlet, therefore the exotic must be in SU(2) representation 1,5..etc.  The octets,27's, and other perfect cube representations may be symmetrically or antisymmetrically contracted into a singlet, therefore both kinds of SU(2) representation are allowed.  The SU(3) contractions of the 3,6,10,15 to the perfect cube 8 and 27 representations are of mixed symmetry and thus forbidden.

Once again, results differ as we vary Lorentz structure. Now if we consider exotics in the $[(1,0)\oplus(0,1)]$ representation we have gluon Lorentz structure 
\begin{equation}
G_{\mu\nu}G^{\mu\nu}\phi_{\rho\sigma}\phi^{\sigma}_{\beta}\phi^{\beta\rho}
\end{equation}
is anti-symmetric under exchange of $\phi$. Therefore the total product of the SU(3)xSU(2) contractions for $\phi$must be antisymmetric. We then get the following triple production operators

\begin{center}
\begin{tabular}{|c|c|c|c|}
\hline 
\multicolumn{4}{|c|}{$G_{\mu\nu}G^{\mu\nu}\phi_{\rho\sigma}\phi_{\beta}^{\sigma}\phi^{\beta\rho}$}\tabularnewline
\hline 
\hline 
gluon contraction & $\phi$SU(3) & $\phi$ SU(2) & $\phi$ Y\tabularnewline
\hline 
$G_{j}^{i}G_{i}^{j}\rightarrow1$ & 1,6,15' & 3,7 & \multirow{8}{*}{0}\tabularnewline
\cline{1-3} \cline{2-3} \cline{3-3} 
$G_{j}^{i}G_{i}^{j}\rightarrow1$ & 3,10,15 & 1,5,9 & \tabularnewline
\cline{1-3} \cline{2-3} \cline{3-3} 
$G_{j}^{i}G_{i}^{j}\rightarrow1$ & 8,27 & 3,7 & \tabularnewline
\cline{1-3} \cline{2-3} \cline{3-3} 
$G_{j}^{i}G_{i}^{j}\rightarrow1$ & 8,27 & 1,5,9 & \tabularnewline
\cline{1-3} \cline{2-3} \cline{3-3} 
$G_{j}^{i}G_{i}^{k}\rightarrow8_{s}$ & 8,27 & 3,7 & \tabularnewline
\cline{1-3} \cline{2-3} \cline{3-3} 
$G_{j}^{i}G_{i}^{k}\rightarrow8_{s}$ & 8,27. & 1,5,9 & \tabularnewline
\cline{1-3} \cline{2-3} \cline{3-3} 
$G_{j}^{i}G_{l}^{k}\rightarrow27$ & 27,64..$ $ & 3,7 & \tabularnewline
\cline{1-3} \cline{2-3} \cline{3-3} 
$G_{j}^{i}G_{l}^{k}\rightarrow27$ & 27,64..$ $ & 1,5,9 & \tabularnewline
\hline 
\end{tabular}
\\
Table 15. Operators for exotic spin-1 triple production from gluon fusion
\end{center}
Where now the total product of the $SU(3)\times SU(2)$ contractions must be antisymmetric.

\subsection{Quark Fusion}
Next, we consider operators which could triply produce exotic states by quark fusion. In this case, we consider operators of the forms $\frac{1}{\Lambda^{2}}\overline{Q^c}QXXX $ and $\frac{1}{\Lambda^{2}}\overline{Q}QXXX $, where $X$ is again a scalar field.

In the first of these operator types, the quarks contract into a color anti-triplet or sextet. To examine these representations for triple production, we look to the notion of SU(3) triality \cite{Georgi:1999wka}. SU(3) representations with 0 triality can be reached through multiplying together 3$n$ fundamentals, where $n$ is a positive integer or zero. As an extension of this idea, the triple product of any SU(3) representation will have a triality of zero. However, $\overline{3}$ and 6 both have a triality of 2. As such, no representation of SU(3) can be triply combined and result in these representations. 

We are then left with only the second operator type, $\frac{1}{\Lambda^{2}}\overline{Q}QXXX $. This would result in the BSM states combining into a color singlet or octet, the constraints for color contraction have been discussed in the previous section. In order to examine U(1)$_Y$ and SU(2) charges- as in the previous section we restrict ourselves to right handed quarks, and we have 8 possible quark bi-linears. 

In all cases the states must be be contracted into an SU(2) singlet and thus must be in  SU(2) odd dimension representations 1,3,5 etc. 

In the case of $\overline{u}u$ and $\overline{d}d$ bi-linears, the total hypercharge of the exotic states is 0. 

In the case of $\overline{u}d$ the hypercharge of the exotic states must be Y=1/3  and in the case of the $\overline{d}u$ bilinear, the total hypercharge of the exotic states is Y=-1/3.

In the case of $\overline{u^c}u$ the hypercharge of the exotic states must be the very fractional Y=-4/9  and in the case of the $\overline{d^c}d$ bilinear, the total hypercharge of the exotic states is Y=2/9. In the case of $\overline{u^c}d$ and $\overline{d^c}u$ bi-linears the hypercharge of the exotic states must be the Y=-1/9.  These exotics have no standard model decays.

We can then construct some of triple production operators that result from the quark fusion with the quark bi-linears. In the table below we consider $\overline{u}u$ and $\overline{d}d$ bi-linears.

\begin{center}
\begin{tabular}{|c|c|c|c|}
\hline 
\multicolumn{4}{|c|}{$\overline{u}u\phi\phi\phi$ $\overline{d}d\phi\phi\phi$}\tabularnewline
\hline 
\hline 
quark contraction & $SU(3)$ & $SU(2)$ & $ $ Y\tabularnewline
\hline 
$\overline{q}^{i}q_{i}\rightarrow1$ & 3,10,15 & 3,7 & \multirow{6}{*}{0}\tabularnewline
\cline{1-3} \cline{2-3} \cline{3-3} 
$\overline{q}^{i}q_{i}\rightarrow1$ & 6,15' & 1,5,9 & \tabularnewline
\cline{1-3} \cline{2-3} \cline{3-3} 
$\overline{q}^{i}q_{i}\rightarrow1$ & 1,8,27 & 1,5,9 & \tabularnewline
\cline{1-3} \cline{2-3} \cline{3-3} 
$\overline{q}^{i}q_{i}\rightarrow1$ & 8,27 & 3,7 & \tabularnewline
\cline{1-3} \cline{2-3} \cline{3-3} 
$\overline{q}^{i}q_{i}\rightarrow8$ & 8,27 & 3,7 & \tabularnewline
\cline{1-3} \cline{2-3} \cline{3-3} 
$\overline{q}^{i}q_{i}\rightarrow8$ & 8,27 & 1,5,9 & \tabularnewline
\hline 
\end{tabular}
\\
Table 16. Dimension 6 operators contributing to exotic spin 0 scalar triple production from quark-antiquark fusion for same type quarks
\end{center}

Above we have invoked symmetry selection rules about the symmetric and antisymmetric products of SU(2) and SU(3) representations discussed before. We have given a representative table for the $\overline{u}u$ and  $\overline{d}d$ quark bi-linears. For concision we note that the $\overline{u}d$ and  $\overline{d}u$ other bilinears will follow the same SU(3) and SU(2) selection rules, but with exotic hypercharges as discussed above.   Bi-linears which couple to the very fractionally charged exotics admit an additional color selection rules for the quark color contractions as we discussed in the pair production section.

\section{Additional Operators}
In this section we will  briefly discuss other types of operators that may lead to particle triple production.  We will also briefly discuss some effective operators that lead to particle decays for some of the exotics models we have uncovered. 

\subsection{Quark-Gluon Fusion}

Triple production of exotic fermions requires a fusion process of one boson and on fermion. The most obvious process  is quark-gluon fusion. The lowest dimension operators that triply produce fermions are

\begin{equation}
    \frac{1}{\Lambda^{4}}G_{\mu\nu}\overline{q}\sigma^{\mu\nu}\psi\overline{\psi}\psi  \qquad \qquad
    \frac{1}{\Lambda^{4}}G_{\mu\nu}\overline{q}\psi\overline{\psi^c}\sigma^{\mu\nu}\psi 
\end{equation}

In this work we will not pursue an in-depth exploration of these operators. These operators occur only at dimension 8 as opposed to the dimension 6 and 7 production operators in this work. We can note some features.  We can briefly examine the color structure second type of operator. 
The tensor product of a quark and gluon must yield $3\otimes 8 = 15 \oplus \overline{6} \oplus 3$.In this operator, the charge conjugation of $\overline{\psi}$ means that all three BSM fermions in the operator will have the same quantum charges. However, there is no SU(3) representation that, contracted with itself three times, will yield a $\overline{15}$, 6, or $\overline{3}$ representation. As such, we cannot build any operators of this type. Therefore there is no true triple production.  

\subsection{additional triple production operators}
We note that from the arguments in the last section about the color contractions of SU(3) triple products we can find some additional interesting exotic triple production operators of exotic scalars involving non-hadronic processes.

At dimension 6, we note exotic triple production from other color singlet processes through lepton fusion

\begin{equation}
\overline{\ell}\ell \phi\phi\phi +  \overline{\ell^c}\ell  \phi\phi\phi 
\end{equation}

The first operator is relevant to possible production at a future muon or $e^+ e^-$ collider. If the leptons are SU(2) singlets we should be able to access the same exotic scalar triple production processes we see from quark fusion in the color singlet color projection for Y=0 exotic states.

And at dimension 7 we can admit the following operators that couple 3 exotics to pairs of electroweak gauge bosons
\begin{equation}
B_{\mu\nu}B^{\mu\nu} \phi\phi\phi +W_{\mu\nu}W^{\mu\nu} \phi\phi\phi +B_{\mu\nu}W^{\mu\nu} \phi\phi\phi
\end{equation}

Again the $B_{\mu\nu}B^{\mu\nu} $ operator should yield the same color and SU(2) selection rules as the gluon fusion operator in the color singlet color projection for exotics with hypercharge Y=0.  
There are some additional SU(2) considerations for the operators that contain 1 and 2 SU(2) field strength tensors.  Namely, the operator proportional to $W^{\mu\nu} $ demand that the SU(2) exotic trilinear be in an SU(2) triplet.  While the operator with two SU(2) field strengths demands they are in a singlet, triplet, or quintuplet. The  SU(2) multiplication of  the exotics still demands that they be in odd dimensional SU(2) representations. Through these operators exotic scalars may be triply produced through vector boson fusion.

\subsection{Exotic Decays}
Not all accessible exotics will have decays into SM particles. Here we briefly discuss some classes of exotics in this work which can eventually decay to SM particles. In this section we consider decays above dimension 7, decays of some states can happen but will occur at arbitrarily high dimension.

The exotics in table 1 are scalars in the  (0,0) Lorentz representation. These particles all have hypercharge Y=0. Particles in the perfect cube representations of SU(3) (1,8,17 etc) can shed SU(3) charge by decaying to the requisite number of SU(3) octets through operators involving $G_{\mu\nu}$. Each $G_{\mu\nu}$ in the effective operator will cost mass dimension 2. At cost of mass dimension 3, color could be shed through coupling to the requisite number of $\overline{q}q pairs$.

As stated before, exotics that are in even dimensional SU(2) representation with hypercharge Y=0 have half integer electric charge an cannot decay to SM states.  

Exotics in odd dimensional representations can shed SU(2) charge by decaying to the requisite number of W bosons through insertions of $W_{\mu\nu}$ in effective operators at a cost of mass dimension 2.  They could also decay to pairs of Higgses $hh^{\dagger}$ at mass dimension 2, or to left handed fermion pairs $\overline{f_L}f_L$ at cost of mass dimension 3.

In computing the decay operators we invoke some of the color-spin selection rules involving portal operators with single exotics\cite{Schwind:2026isl}.

\begin{center}
\begin{tabular}{|c|c|c|c|c|}
\hline 
\multicolumn{5}{|c|}{$\phi$ decays}\tabularnewline
\hline 
\hline 
(SU(3),SU(2),U(1)) & operator & decay & dimension & \tabularnewline
\hline 
(1,1,0) & $XF_{\mu\nu}^{1,2,3}F_{\mu\nu}^{1,2,3}$ & gg,VV & 5 & \tabularnewline
\hline 
 & $XHH^{\dagger}$, X$HQ_{L}\overline{\overline{q_{R}}}$ & hh,hq & 3,5 & \tabularnewline
\hline 
(8,1,0) & X$G_{\mu\nu}G_{\mu\nu}$ & gg & 5 & \tabularnewline
\hline 
(8,3,0) & X$G_{\mu\nu}W_{\mu\nu}$ & gV & 5 & \tabularnewline
\hline 
(10,1,0) & X$G_{\mu\nu}\overline{q}\sigma^{\mu\nu}q$ & gq & 6 & \tabularnewline
\hline 
(10,3,0) & X$G_{\mu\nu}\overline{Q}\sigma^{\mu\nu}Q$ & ggqq & 6 & \tabularnewline
\hline 
(27,3,0) & $XG_{\mu\rho}G^{\rho\sigma}W_{\sigma}^{\mu}$ & ggV & 7 & \tabularnewline
\hline 
(64,1,0) & X$G_{\mu}^{\rho}G_{\rho\nu}\overline{q}\sigma^{\mu\nu}q$ & ggqq & 8 & \tabularnewline
\hline 
(64,3,0) & X$G_{\mu}^{\rho}G_{\rho\nu}\overline{Q}\sigma^{\mu\nu}Q$ & ggqq & 8 & \tabularnewline
\hline 
\end{tabular}
\\
Table 17. Lowest dimensional operators through which some of the exotic doubly and triply produced particles can decay
\end{center}

Some of the rules in decaying these particles are similar to hadronization computations for exotics \cite{Profumo:2020zgi}.  Not all exotics accessible through double and triple production have decays to Standard Model particles. For example in several tables we enumerate stable fractionally charged particles. Perhaps more innocuous are colored integer charged particles that also  have no decay into SM particles,these would presumably form fractionally charged R-hadrons. Searches for fractionally charged states are an interesting subsection of collider phenomenology, for example \cite{CMS:2024eyx}\cite{ATLAS:2023uce}.

\section{Conclusions}
We have discussed some speculative effective operators, trying to feel out the outer limit of exotic EFT field theories with SU(3) charged particles. We have discussed the pair and triple production of states with in unusual SU(3) representation, in particular the double production of representations as opposed to representation and its conjugate. We have cataloged the quantum numbers of exotic scalars and fermions that can be double produced from gluon fusion from the various orthogonal color projections, and we have studies selection rules for these processes.  We have studied quark fusion double production processes of exotic bosons and fermions for the various types of quark bi-linears and Lorentz structures.  We have also   studies the exotic triple production of bosons from gluon fusion and quark fusion and noted the various spin-gauge selection rules. We also discussed a few color singlet production processes for exotic particles through lepton and vector bosons fusion, and briefly discussed exotic particle decays.  We note that not all particles in the portal may decay to SM particles, some due to fractional electric charge. 

The particle triple production is very exotic, we have also listed various gluon and quark fusion operators with Lorentz and color  structure that distinguishes them from processes  that evolve from tree level QCD gauge couplings. There is much work for detailed phenomenological studies. In particular, exotic particle triple production. Exotic particle double production studies of  particular interest focusing on the of the color projections flow exotics operators would be a fruitful field of study.

Also interesting would be the phenomenological study of those doubly or triply produced exotics in the higher representations of SU(2). These as they contain multiply charged states. We see from the decay charts that some of these decay only through high dimensional operators, and could perhaps be long lived.  

\bibliographystyle{JHEP}

\bibliography{biblq.bib}

\end{document}